\pdfoutput=1
\documentclass[%
prb, twocolumn, superscriptaddress
]{revtex4-2}

\usepackage{mathrsfs}
\usepackage[normalem]{ulem}
\usepackage{graphicx}%
\usepackage{eso-pic}
\usepackage{dcolumn}%
\usepackage{bm}%
\usepackage[dvipsnames]{xcolor} 
\usepackage{amsmath}

\usepackage{hhline}

\makeatletter\@secpenalty=0\makeatother
\begin{document}

\title{
\textbf{Excitation of high-intensity spin waves by a uniform microwave field
}
}

\author{Julia Kharlan}
\affiliation{
Institute of Spintronics and Quantum Information, Faculty of Physics, Adam Mickiewicz University, Pozna\'n, Poland
}
\affiliation{
V. G. Baryakhtar Institute of Magnetism of the National Academy of Sciences of Ukraine, Kyiv, Ukraine
}
\affiliation{G. V. Kurdyumov Institute for Metal Physics of the National Academy of Sciences of Ukraine,  Kyiv, Ukraine}

\author{Ekaterina Pribytova}
\affiliation{
CEITEC BUT, Brno University of Technology, Brno, Czech Republic
}

\author{Piotr Graczyk}
\affiliation{
Institute of Molecular Physics, Polish Academy of Sciences, Poznan,
Poland
}

\author{Vladyslav Borynskyi}
\affiliation{
V. G. Baryakhtar Institute of Magnetism of the National Academy of Sciences of Ukraine, Kyiv, Ukraine
}
\author{Jakub Holobrádek}
\affiliation{
CEITEC BUT, Brno University of Technology, Brno, Czech Republic
}

\author{Jan Kl\'ima}
\affiliation{
CEITEC BUT, Brno University of Technology, Brno, Czech Republic
}

\author{Ond\v{r}ej Wojewoda}
\affiliation{
CEITEC BUT, Brno University of Technology, Brno, Czech Republic
}

\author{Michal Urbánek}
\affiliation{
CEITEC BUT, Brno University of Technology, Brno, Czech Republic
}

\author{Jarosław W. Kłos}
\email[Corresponding author: ]{klos@amu.edu.pl}
\affiliation{
Institute of Spintronics and Quantum Information, Faculty of Physics, Adam Mickiewicz University, Pozna\'n, Poland
}

\author{Vladimir Golub}
\affiliation{
V. G. Baryakhtar Institute of Magnetism of the National Academy of Sciences of Ukraine, Kyiv, Ukraine
}

\begin{abstract}
Spin waves with finite wave vectors are the information carriers in magnonics, but their efficient excitation usually requires nanoscale antennas. In a continuous ferromagnetic film, a spatially uniform microwave field excites the ferromagnetic resonance (FMR) mode only. No spin waves with finite in-plane wave vectors are generated. Using cavity FMR, we show that in a thin permalloy film covered by a periodic array of gold stripes, a uniform microwave field normal to the film excites up to 13 spin-wave modes with finite in-plane wave vectors set by the stripe period. Remarkably, the intensities of the lowest modes are comparable to or even exceed that of the uniform mode. The high-intensity modes appear only when the microwave flux passes through the film. We show that the effect originates from the eddy currents induced by the microwave flux. The stripes, coupled to the film galvanically or capacitively, take over a large part of these currents and carry them along their length. Since the currents in all stripes oscillate in phase, the array acts as a secondary antenna whose field is periodic across the film and drives spin waves with wavelengths equal to integer fractions of the stripe period. A network model of this film–stripe metamaterial, which yields the stripe currents and their field, reproduces the positions, intensities and angular evolution of the modes. Since the excited wave vectors are selected simply by the stripe period, such hybrid metal–ferromagnet structures offer a straightforward way to excite spin waves with wave vectors chosen by design, without nanoscale antennas.
\end{abstract}

\maketitle

\section{\label{sec:level1}Introduction\protect}
Magnetic resonance \cite{Farle} provides a basis for non-volatile magnetic random access memories, a wide range of logic devices, filters, frequency-selective power limiters, isolators, and circulators \cite{Wang}. These devices typically exploit the ferromagnetic resonance (FMR) mode, which for conventional ferromagnetic (FM) materials has characteristic frequencies in the 1–10 GHz range. Meanwhile, the rapid growth in information
transmission and processing requires an increase in operating frequencies to tens or even hundreds of gigahertz. For example, the announced FR2 band for future 5G
systems covers 24–71 GHz \cite{5G}. This requires developing a new element base and establishing the physical principles of operation of these elements in this frequency range. 

The straightforward way to achieve such high frequencies is to increase the applied DC magnetic
field, which results in an increase of the resonance frequency by approximately 30 GHz/T \cite{High_field1,Hight_field2}. However,  strong magnetic fields are hardly compatible with compact and energy-efficient devices. Another approach is to synthesize hard magnetic materials, where the increase of the natural frequencies is related to the increase of magnetocrystalline anisotropy. However, their practical application is restricted by high magnetic losses (damping constants typically exceed $\alpha>0.1$ \cite{anisotropy1,Becker2014_apl}). Antiferromagnets offer an alternative route to high-frequency dynamics, with characteristic frequencies in the sub-terahertz and terahertz range (approximately 0.3–3 THz) \cite{AFM1,AFM2}, but these frequencies largely exceed the target microwave range. Besides, the excitation and detection of antiferromagnetic spin dynamics is quite a sophisticated problem. 

Standing spin waves (SWs) offer an attractive solution for accessing high frequencies in low external magnetic fields, where frequency increases due to the inhomogeneous exchange  \cite{kakazei2004,kharlan2019}. However, their excitation in thin films is challenging. A spatially uniform ac magnetic field can excite only standing SW modes across the film thickness in sufficiently thick films, but it is not capable of exciting modes with a finite in-plane wave vector. Such in-plane standing SWs can be realized in confined magnetic structures, where the boundaries quantize the allowed wave vectors and enable their excitation by a spatially uniform ac field. However, another limitation arises: the excitation efficiency of higher-order modes decreases approximately quadratically with mode number. As a result, the excitation is typically restricted to the first few modes, making access to the high-frequency part of the SW spectrum difficult.

\begin{figure}[t]
\includegraphics[width=\columnwidth]{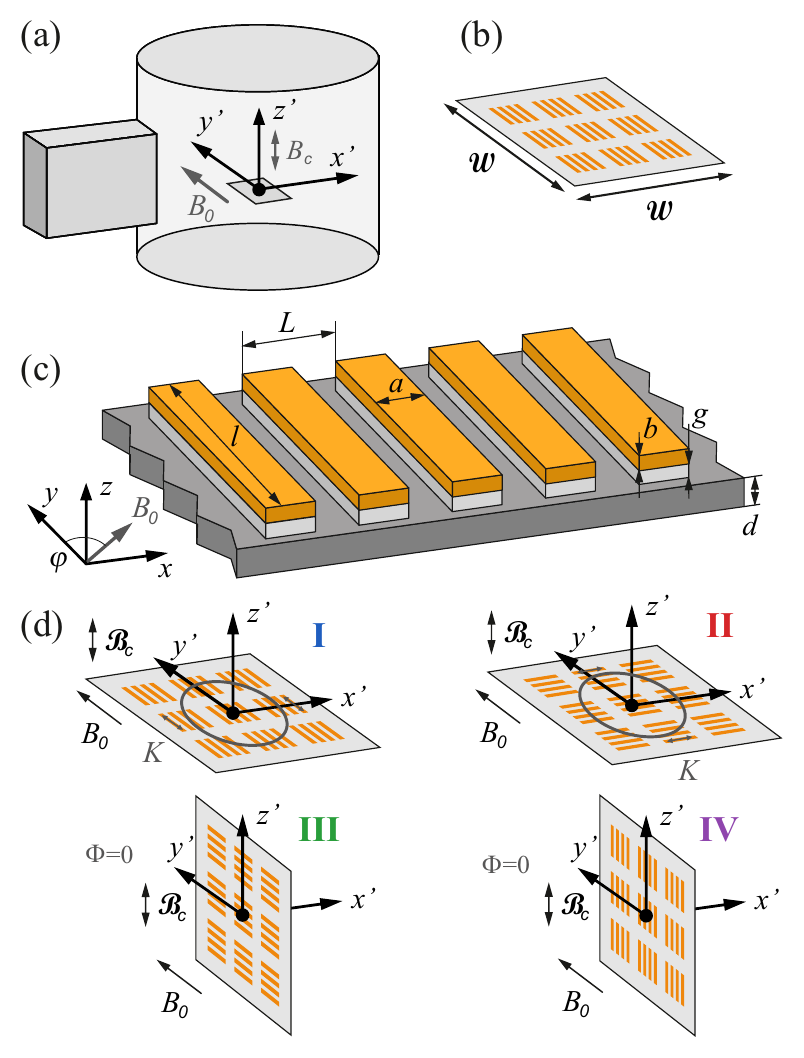}
\caption{(a) Cylindrical TE$_{011}$ microwave cavity with the
rectangular coupling waveguide; the sample is at the cavity centre. In
the laboratory frame $(x',y',z')$ the static field $\bm B_0$ is along
$y'$ and the microwave magnetic field $B_c$ along the cavity axis $z'$.
(b) Sample: ferromagnetic film of size $\mathcal W\times\mathcal W$ covered by square
groups of conducting stripes (the numbers of groups and of stripes in a
group are illustrative). (c) Detail of the periodic array: conducting
stripes of width $a$, thickness $b$, length $l$ and period $L$ on a
ferromagnetic film of thickness $d$; the stripes lie on the adhesion and spacer layers, which are present only below the stripes; $g$ is the thickness of the spacer and $s$ the distance between the stripes and the film (Table~\ref{tab:samples}). The local axes are $x$ across the
stripes, $y$ along them and $z$ along the film normal; $\varphi$ is the
angle between $\bm B_0$ and the stripes. (d) Measurement
configurations. In I and II the film lies in the $x'y'$ plane and the
microwave field at the film, $\bm{\mathcal B}_c$, is normal to it; its
flux induces currents circulating over the sample (sheet current
density $\bm K$). In III and IV the film lies in the $y'z'$ plane,
$\bm{\mathcal B}_c$ is in the film plane and its flux through the film
vanishes ($\Phi=0$). The stripes are parallel to $\bm B_0$
($\varphi=0^\circ$) in I and III and perpendicular to it
($\varphi=90^\circ$) in II and IV.}
\label{fig:geometry}
\end{figure}

Several approaches have been developed to overcome the wave-vector mismatch between long-wavelength microwave fields and short-wavelength spin waves. A prominent example is the use of magnonic grating couplers, in which periodic arrays of ferromagnetic nanoelements enable the excitation of spin waves with wavelengths far below the characteristic dimensions of the microwave antenna \cite{Yu2013_ncomms,Yu2016_ncomms,Maendl_apl2018,Liu2018_ncomms,Watanabe2023_am}, or of magnetic antennas \cite{Che2020_ncomms}. Alternatively, a spatially uniform microwave magnetic field can be coupled to propagating spin waves via the spatially localized dynamic dipolar field generated by a resonantly excited ferromagnetic nanoelement \cite{Au2012_apl}. Localized magnetization dynamics associated with magnetic textures, such as vortex cores \cite{Wintz2016_nnano,Dieterle2019_prl}, as well as spatial variations in the effective magnetic field arising from magnetic anisotropy modulation \cite{Hamalainen2017_prappl} or the presence of edges and domain structures \cite{Lohman_jmmm2017,Trager2021_prb,Trager2020_nanoscale}, have also been employed to excite finite-wave-vector spin waves using spatially uniform or quasi-uniform microwave magnetic fields. A common feature of these approaches is the exploitation of spatial nonuniformities in magnetic properties or magnetization dynamics, e.g.\ in nanodot lattices \cite{Saha2013_afm} to enable coupling to short-wavelength spin waves. In contrast to these approaches, we investigate the excitation of short-wavelength spin waves by microwave-induced currents in nonmagnetic metallic stripes.

In this work, we experimentally demonstrate the excitation of in-plane quantized standing spin-wave modes using the cavity FMR technique. These modes are driven by a spatially uniform external microwave magnetic field in an FM film covered by a periodic array of metallic stripes. Moreover, the intensity of higher-order modes decreases much more slowly with the mode number in comparison with SWs in confined magnetic elements, allowing us to resolve up to 10–13 SW modes. Remarkably, the intensities of the lowest-order SW modes can substantially exceed that of the uniform mode. This unexpected behavior is particularly striking because in such experiments SW intensities are much lower than that of the uniform mode.  It will be shown that the origin of such SWs is related to in-plane eddy currents arising in such a metamaterial under the action of an ac magnetic field, which is normal to the film plane. Metal stripes serve as secondary antennas generating a spatially nonuniform magnetic field, exciting both homogeneous FMR precession and SWs. Eddy currents also effectively screen the external magnetic field and reduce the direct excitation of the FMR mode, as known from broadband FMR of thin conducting films \cite{Bailleul2013_apl,Maksymov2014_jap}, where they also excite thickness modes \cite{Kostylev2009_jap,Kennewell2010_jap}. Importantly, the resonance frequencies of the discrete SW modes are determined by the periodicity of the stripe array. This provides a simple way to tune the SW spectrum and can be useful for magnonic and spintronic applications, including frequency-selective filters, resonators, and other devices for high-frequency signal processing. It is worth noting that similar effects have also been observed in our recent experiments on Py films patterned by superconducting Nb stripes on a coplanar waveguide (broadband FMR).

\section{\label{sec:level1}Experiment}

\subsection{\label{sec:level2}Materials}
The Permalloy (Py) film with a nominal thickness of 20~nm was deposited by electron-beam evaporation on a 4-inch Si wafer covered with 285~nm of thermal SiO$_2$. The wafer was then cut into $10\times10$~mm$^2$ pieces, on which the different variants of the Au stripes were prepared. The stripes [Fig.~\ref{fig:geometry}(b,c)] were fabricated by electron-beam lithography (20~kV) in a 270~nm thick PMMA resist (AR-P 679.04), followed by deposition and lift-off. They are 225~\textmu m long and arranged in groups repeated with a 250~\textmu m pitch in both directions. The Au stripes were evaporated on a Ti adhesion layer (3~nm for S2 and S3, 5~nm for S4--S7). In S2, a Ti(3~nm)/SiO$_2$(5~nm) bilayer was evaporated below the Ti/Au stripes. The sample with the Nb stripes (S1) was prepared earlier on a separately deposited Py film of the same nominal thickness; here, a 5~nm SiO$_2$ spacer was evaporated and 100~nm of Nb was deposited by magnetron sputtering. The spacers are present only below the stripes. $\sim3\times3$~mm$^2$ pieces of the films were cut for the cavity FMR measurements.

The thickness of the Py film, $d=16.0\pm0.4$~nm, was determined by X-ray reflectivity (XRR) on a piece of the same wafer, and its exchange stiffness, $A=9.7\pm0.6$~pJ/m, from the frequency of the first perpendicular standing spin wave (PSSW) measured by Brillouin light scattering (BLS) (Supplemental Material, Secs.~S6 and S7).
The Ti and SiO$_2$ layers, present only below the stripes, increase the distance between the Au stripes and the Py film to $s=11$~nm in S2, $s=3$~nm in S3 and $s=5$~nm in S4--S7 (in S1, with the SiO$_2$ spacer only, $s=g=5$~nm); this distance is used in the calculation of the stripe field. The conductivity of Ti films a few nanometres thick is about $4\times10^5$~S/m~\cite{Day1995}, so the Ti layers carry a negligible part of the current (Supplemental Material, Sec.~S4).
The geometrical parameters of the samples are listed in Table~\ref{tab:samples}.

\begin{table}[h]
\caption{Geometrical parameters of the samples: stripe width $a$, stripe thickness $b$, period $L$, thickness of the Py film $d$, thickness of the dielectric spacer between the stripes and the film $g$. Stripes are made of Nb for S1 and of Au for all other samples. $L$ is given in \textmu m, all other lengths in nm. The distance between the stripes and the Py film, which includes the Ti layers, is $s=5$~nm for S1 and S4--S7, $s=11$~nm for S2 and $s=3$~nm for S3.
The last column gives the layers between the Py film and the stripe (from the bottom, thicknesses in nm); Ti is the adhesion layer of Au. The values of $a$ are nominal. For S1, $d$ was obtained from the positions of the lines (Supplemental Material, Sec.~S8).
}
\centering
\begin{tabular*}{\columnwidth}{@{\extracolsep{\fill}}lcccccl@{}}
\hline\hline
Sample & $a$ & $b$ & $L$ & $d$ & $g$ & Layers\\
\hline
S1 (Nb) & 400 & 100 & 5 & 17.2 & 5 & SiO$_2$\,5\\
S2 (Au) & 400 & 90 & 5 & 16 & 5 & Ti\,3/SiO$_2$\,5/Ti\,3\\
S3 (Au) & 400 & 90 & 5 & 16 & 0 & Ti\,3\\
S4 (Au) & 400 & 50 & 5 & 16 & 0 & Ti\,5\\
S5 (Au) & 400 & 20 & 5 & 16 & 0 & Ti\,5\\
S6 (Au) & 400 & 90 & 2.5 & 16 & 0 & Ti\,5\\
S7 (Au) & 200 & 90 & 5 & 16 & 0 & Ti\,5\\
\hline\hline
\end{tabular*}
\label{tab:samples}
\end{table}

\subsection{\label{sec:level2}Measurements}

\begin{figure}[t]
\includegraphics[width=\columnwidth]{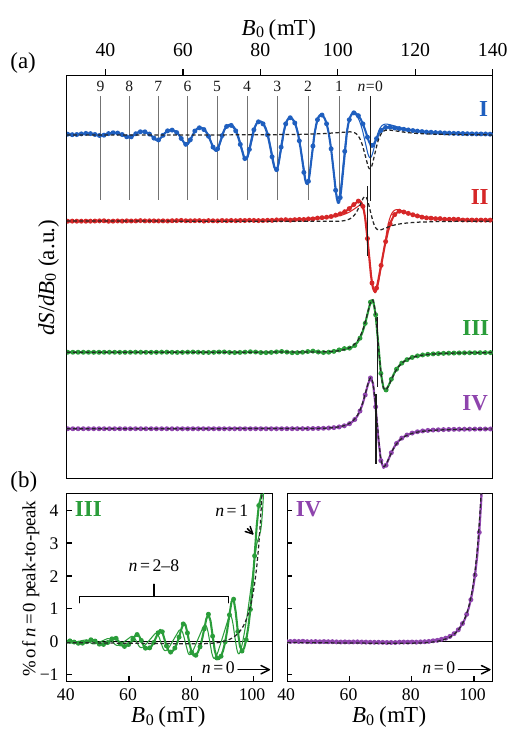}
\caption{FMR spectra of sample S2.
(a) Configurations I--IV (Fig.~\ref{fig:geometry}(d)).
Thick lines with points: measured $dS/dB_0$; thin lines: theory; dashed
lines: theory for the uniform mode ($n=0$) alone. The vertical lines
mark the calculated resonance fields: of the modes $n=0$--9 for the configuration I and of
the $n=0$ mode for the configurations II--IV. Spectra are normalized and shifted
vertically. The stripe axis lies at $5.5\pm0.5^\circ$ from the goniometer zero
(Fig.~\ref{fig:transition}); configuration I is represented by the spectrum at the goniometer angle $0^\circ$ ($\varphi=-5.5^\circ$), the top spectrum of Fig.~\ref{fig:transition}, and configuration II by that at $90^\circ$ ($\varphi=84.5^\circ$; the bottom spectrum of Fig.~\ref{fig:transition}); the theory is calculated for these angles. (b) Enlarged low-field part of the spectra for the configurations III and IV, in per cent of the peak-to-peak amplitude $\mathcal I_0$ of the $n=0$ line: weak stripe-induced lines ($n=1$--8) appear only in III (see text for the details).}

\label{fig:configurations}
\end{figure}

\begin{figure}[t]
\includegraphics[width=\columnwidth]{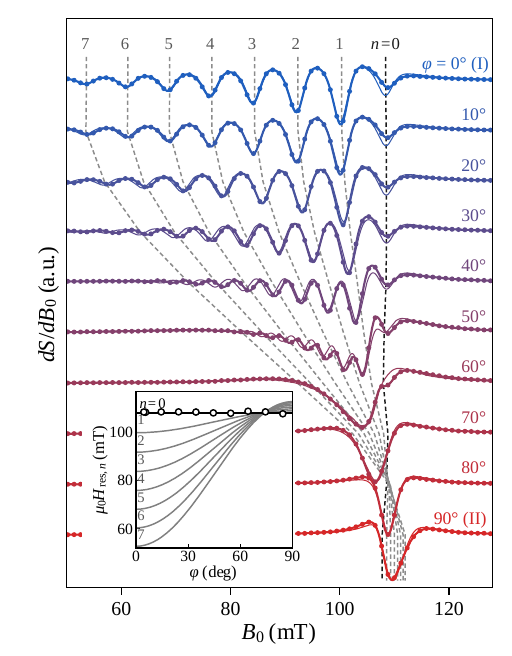}
\caption{The evolution of the spectrum of sample S2 with the variation of the azimuthal angle ($dc$ magnetic field is in the film plane)  from configuration I to configuration II in steps of
$10^\circ$. The labels give the nominal angle $\varphi$, i.e.\ the goniometer reading; the actual angle $\varphi$ between $\bm B_0$ and the stripes is smaller by $5.5\pm0.5^\circ$, as follows from the symmetry of the angular dependence (Supplemental Material, Sec.~S5), which is taken into account in the theoretical fit. Thick lines with points: experiment; thin lines: theory.
Spectra are normalized and shifted vertically.  The dashed lines show calculated
resonance field angular variation for the modes $n=0$--7. The detailed theoretical angular dependence is presented in the Inset: resonance fields of the modes $n=0$--7 as functions of $\varphi$ (lines) and the positions of the $n=0$ line obtained from the fits of the measured spectra (circles).}
\label{fig:transition}
\end{figure}

Magnetic resonance spectra were recorded at room temperature using an electron spin resonance spectrometer Bruker ELEXSYS E500 operating at 9.87~GHz (X-band), equipped with an automatic goniometer, allowing  both in-plane and out-of-plane rotation of the samples. In the experiments the microwave excitation field $\bm{\mathcal B}_c$ was always perpendicular to the external static field $\bm B_0$. 

The typical spectra obtained for the four configurations [Fig.~\ref{fig:geometry}(d)] for sample S2 are presented in Fig.~\ref{fig:configurations}. The appearance of multiple standing SW spectra with mode intensities comparable with the intensity of the homogeneous FMR mode was observed for all samples when the static field was applied along the stripes ($y$-direction) while the alternating field was perpendicular to the film plane (configuration I).

Weak higher-order SW lines were also observed in configuration III, when $\bm B_0$ was along the stripes but $\bm{\mathcal B}_c$ lay in the film plane, perpendicular to the stripes (along the $x$-direction). Their resonance fields are the same as for the out-of-plane $\bm{\mathcal B}_c$, but their intensities are only about 2\,\% of that of the main FMR line [green line, Fig.~\ref{fig:configurations}(b)]. Finally, if $\bm{\mathcal B}_c$ was along the stripes (configuration IV), no SW modes were observed and the spectrum contained only a single FMR line (violet line). 

Having investigated the influence of the dynamical field configuration on the SW spectrum, the next question arises: what is the impact of the static field orientation? The evolution of the FMR spectrum with azimuthal angle (the static field is rotated in the film plane) when the alternating field is perpendicular to the film plane is shown in Fig.~\ref{fig:transition} for sample S2.
The values near the curves give the goniometer reading (see the caption).
It is clear that the excitation of SW modes is most efficient when $\bm B_0$ is along the stripes ($\varphi=0^\circ$). As $\bm B_0$ deviates from the $y$-axis, the distance between the peaks decreases with the corresponding  reduction of the SW mode intensities. When $\varphi = 90^{\circ}$, no SW excitation is observed and only a single mode is visible.

\begin{figure}[tbp]
\includegraphics[width=\columnwidth]{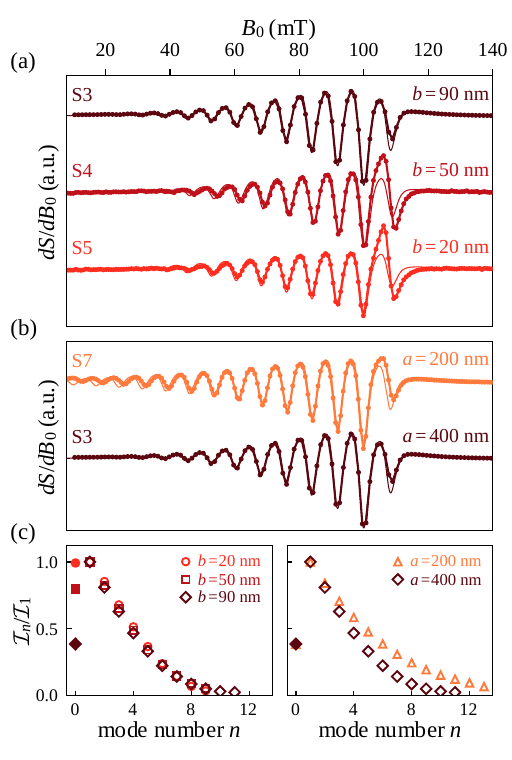}
\caption{FMR spectra recorded in the configuration I for samples with Au stripes on a Ti adhesion layer (S3, S4, S5, S7). (a) The stripe width is $a=400$~nm and the thicknesses are
$b=90$, 50 and 20~nm (samples S3, S4 and S5). (b) The stripe thickness
$b=90$~nm and the widths are $a=200$ and 400~nm (samples S7 and S3). Thick lines
with points: experiment; thin lines: theory with the same material
parameters as for sample S2 (bulk conductivity of Au), $d=16$~nm for all samples and the stripe--film distance $s$ of each sample. The amplitude, the field offset and a linear background of the theory are fitted for each spectrum in the range 30--145~mT (Appendix~\ref{app:signal}). For each sample the zero of the goniometer ($\bm B_0$ along the stripes) was determined from the mirror symmetry of its in-plane rotation series, and the spectrum measured closest to it is shown: $\varphi=-1.5^\circ$ (S3), $4.75^\circ$ (S4), $1^\circ$ (S5) and $7^\circ$ (S7); the theory is calculated for these angles. Spectra are normalized and shifted vertically. (c)
Intensities of the lines, $\mathcal I_n$, relative to the $n=1$ line, obtained
from fits of the measured spectra; full symbols: uniform mode ($n=0$),
open symbols: stripe-induced modes ($n\ge1$).}
\label{fig:thickness}
\end{figure}

The next step was devoted to the investigation of the influence of the geometrical parameters of the stripes, namely the thickness $b$ and the width $a$, on the SW excitation. Taking into account that the SW excitation is most efficient when the dynamical field $\bm{\mathcal B}_c$ is perpendicular to the film plane and the static field $\bm B_0$ is applied along the stripes, the spectra were recorded for this particular field configuration.

Figure~\ref{fig:thickness}(a) shows normalized FMR spectra for samples S5, S4, and S3 having different Au stripe thicknesses $b = 20$, 50, and 90~nm, respectively, but with the same $a = 400$~nm and $L = 5~\mu$m. It should be stressed that stripes with a thickness of 20~nm only are still capable of exciting up to six SW modes with intensities comparable to that of the homogeneous mode. The positions of the resonance peaks are the same for these three samples.

Figure~\ref{fig:thickness}(b) shows normalized FMR spectra for samples S7 and S3 with the same stripe thickness $b = 90$~nm and period $L = 5~\mu$m, but with two different values of the Au stripe width, namely $a = 200$ and 400~nm, respectively. The intensity of the SW modes does not significantly depend on the stripe width. At the same time, narrowing the stripe leads to an increase in the number of visible SW modes: up to 13 modes ($n=1$--13) are observed below the "main" FMR peak for the sample with $a = 200$~nm [Fig.~\ref{fig:thickness}(b,c)]. Meanwhile, in the case of $a = 400$~nm, the number of visible modes is of about 10. The resonance mode positions for these two samples are practically the same taking into account the error in sample mounting on the holder (see Supplemental Material, Sec.~S5). The theoretical calculations were carried out with the same $d=16$~nm and $A=9.7$~pJ/m for samples S2--S7, which were prepared in the same technological run.
Relative intensities of the SW modes, normalized to the intensity of the first standing SW mode, are presented in Fig.~\ref{fig:thickness}(c): full and open symbols correspond to the uniform and SW modes, respectively.

Summarizing the results of the experimental investigations the following conclusions can be formulated: (i) the resonance mode positions do not depend on the stripe thickness or width, but are determined by the interstripe distance and the thickness of the FM film (see below for the details) only; (ii) the resonance fields are almost the same for all samples, except for S6, where the inter-stripe distance $L$ is half of that for the other samples (see below). 

The influence of the galvanic contact between the Py film and the stripes can be judged by comparing samples S2 and S3, which have the same stripes ($a=400$~nm, $b=90$~nm); in S2 the stripes are separated from the film by a 5~nm SiO$_2$ spacer, in S3 they lie on the film with only a 3~nm Ti adhesion layer. Their spectra in configuration I have the same line positions (within 1~mT) and the same relative intensities of the stripe-induced modes within a few per cent ($\mathcal I_2/\mathcal I_1=0.79$ and 0.81, $\mathcal I_5/\mathcal I_1=0.30$ and 0.33 for S2 and S3); only the uniform mode is somewhat stronger in S3 ($\mathcal I_0/\mathcal I_1=0.39$ against 0.28). The model reproduces both spectra equally well ($R^2=0.97$ for S2 and 0.98 for S3). 

We have also examined the effect of the conductivity of the stripes. The substitution of gold stripes by niobium ones (sample S1), which have a lower conductivity at room temperature, results in some decrease of the SW mode intensities with respect to that of the FMR peak. However, the SW mode positions remain unchanged. The positions and the decrease of the intensities of the lines $n\geq1$ agree with the model for $\sigma_{\rm Nb}=3.7\times10^6$~S/m, whereas the uniform line ($n=0$) is about six times stronger than calculated (Supplemental Material, Sec.~S8).  

\section{\label{sec:level1}In Search of the Mechanism
of spin wave excitation}

\begin{figure}[tbp]
\includegraphics[width=\columnwidth]{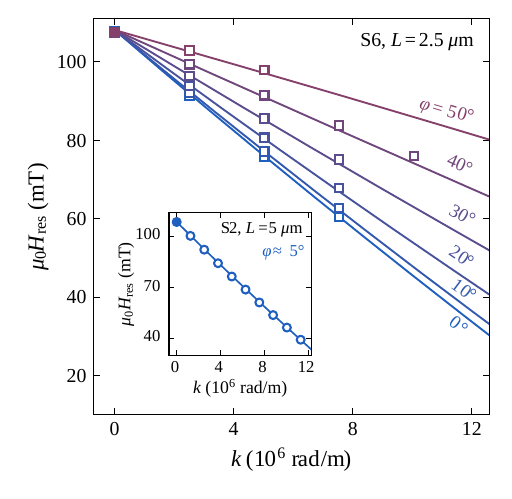}
\caption{Resonance fields of the modes versus the wave vector
$k_n=2\pi n/L$ for sample S6 ($a=400$~nm, $b=90$~nm, $L=2.5~\mu$m) for
in-plane rotation of $\bm B_0$. The labels give the goniometer reading reduced by $10^\circ$; the actual angles $\varphi$ between $\bm B_0$ and the stripes, corrected for the offset of the stripe axis from the goniometer zero ($9.25\pm0.5^\circ$, found from the symmetry of the spectra over a full rotation), are $0.75^\circ$ larger than the labels. The colours are as in
Figs.~\ref{fig:configurations} and \ref{fig:transition}. Inset: the same
dependence for sample S2 ($L=5~\mu$m) in configuration I
($\varphi\approx5^\circ$). Halving the period doubles the spacing
$2\pi/L$ of the selected wave vectors, so S6 shows half as many lines as
S2 in the same field range. Symbols: resonance fields from fits of the
measured spectra (lines with at least 5\% of the intensity of the $n=0$
line), squares for S6 and circles for S2; full symbols: $n=0$, open
symbols: $n\ge1$. Lines drawn through the data are theoretical calculations using Eq.~(\ref{eq:omega}) for the actual angles and material parameters.}
\label{fig:dispersion}
\end{figure}
The analysis of the experimental data has shown that the position of the SW modes can be perfectly described by the well-known dispersion
relation for bulk SWs in uniformly magnetized thin
ferromagnetic films, Eqs.~(\ref{eq:omega}) and (\ref{eq:omegas}). For S2 it was also confirmed by micromagnetic simulations (MuMax3~\cite{Vansteenkiste2014_aipadv}).

The effective magnetization, $M_{\rm eff}=M_s+H_a$, and 
the gyromagnetic ratio for all samples were determined from the out-of-plane angular dependences of the resonance fields, fitting the angular dependence of the resonance field of the homogeneous mode. 
 The surface anisotropy was evaluated taking the typical value of $M_s=800$~kA/m for Permalloy. BLS measurements provided the exchange stiffness value. The determined material parameters as well as the other parameters used in all calculations are
collected in Table~\ref{tab:material}.

\begin{table}[t]

\caption{Material parameters used in the calculations (sample S2). For
the other samples, and for the dispersion relation in
Fig.~\ref{fig:dispersion}, $M_{\rm eff}$ lies within 745--755~kA/m for S3--S7; for S1, whose Py film was deposited separately, see Supplemental Material, Sec.~S8. The film thickness $d$ was measured by XRR and the exchange stiffness $A$ was obtained from the BLS frequency of the PSSW (Supplemental Material, Secs.~S6 and S7); $M_{\rm eff}$ and $\gamma$ were fitted to the out-of-plane angular dependence of the FMR field, and $\Gamma_H$ to the FMR linewidth; $\alpha=\gamma\mu_0\Gamma_H/\omega$.}
\label{tab:material}
\centering
\begin{tabular*}{\columnwidth}{@{\extracolsep{\fill}}lr@{}}
\hline\hline
Py film thickness (XRR), $d$ & 16~nm\\
saturation magnetization, $\mu_0M_s$ & 1.005~T\\
anisotropy field, $\mu_0H_a$ & $-63$~mT\\
effective magnetization, $M_{\rm eff}$ & 750~kA/m\\
gyromagnetic ratio, $\gamma/2\pi$ & 29.3~GHz/T\\
exchange stiffness (BLS), $A$ & 9.7~pJ/m\\
Gilbert damping, $\alpha$ & 0.0086\\
half linewidth, $\mu_0\Gamma_H$ & 2.9~mT\\
Py conductivity (assumed), $\sigma_{\rm Py}$ & $3\times10^6$~S/m\\
Au conductivity, $\sigma_{\rm Au}$ & $4.1\times10^7$~S/m\\
Nb conductivity (S1), $\sigma_{\rm Nb}$ & $3.7\times10^6$~S/m\\
Ti conductivity (3--5~nm film)~\cite{Day1995}, $\sigma_{\rm Ti}$ & $4\times10^5$~S/m\\
SiO$_2$ permittivity, $\epsilon_r$ & 3.9\\
\hline\hline
\end{tabular*}
\end{table}

The resonance fields of the modes, measured for sample S6 ($L=2.5~\mu$m) at several in-plane angles $\varphi$ of $\bm B_0$ with respect to the stripes, and for sample S2 ($L=5~\mu$m) in configuration I, are compared with Eq.~(\ref{eq:omega}) in Fig.~\ref{fig:dispersion} as functions of the wave number $k_n=2\pi n/L$. The analytical calculations perfectly fit the experimental results and reproduce the dependence of the positions of the SW peaks on the period of the stripe arrays. 

The appearance of a multiple standing spin-wave spectrum in a continuous FM film cannot be explained in terms of a magnonic crystal, where periodicity is created by the spatial variation of surface magnetic anisotropy arising due to the interfaces with Au stripes. The spectra of sample S2 (with a 5~nm dielectric spacer between the stripes and the film) and of sample S3 with the same stripes lying on the film with only a Ti adhesion layer have the same line positions and similar intensities, so the modulation of surface anisotropy can be excluded from consideration. Besides, if this were the case, the spectra would be qualitatively similar for different orientations of the exciting alternating field for all configurations I-IV.

Due to the small surface area and thickness (much less than the skin depth) of the gold stripes, they cannot strongly modify the external alternating magnetic field. Eddy currents circulating within individual stripes are also weak, providing a magnetic field at least two orders of magnitude lower than required for the explanation of observed spectra (Supplemental Material, Sec.~S4). The situation cannot be improved dramatically even when a possible feedback mechanism is taken into account, in which the stray fields generated by the spin waves (excited by eddy currents) can create additional currents in the stripes enhancing in turn SW excitation. Our calculations have shown that stray fields generated by the SWs are much smaller than the external ac magnetic field and cannot provide significant enhancement of SW excitation (Supplemental Material, Sec.~S4). Besides, eddy currents should flow in opposite directions along the sides of the stripes, and the fields generated should facilitate the emergence of SWs having wave numbers close to 1/a. Data analysis has shown that, to obtain the observed dependence of the SW amplitudes on the wave number [Fig.~\ref{fig:thickness}(c)], the currents in the stripe at a given moment of time should flow in one direction within the stripe (longitudinal currents, Supplemental Material, Sec.~S4). 

As a possible addition to the discussion, one could also consider the following mechanism of the appearance of such currents. The external ac magnetic field results in precession of the magnetization and if the magnetization has an in-plane component perpendicular to the stripe length, then, according to Faraday's law, it could result in the appearance of an electric field along the stripe. The emerging currents can produce an inhomogeneous magnetic field in the film, resulting in the appearance of SWs. However, our estimates show that for the 16~nm thick Py film the lines produced by this mechanism are weaker than the observed ones by several orders of magnitude, in all configurations (Supplemental Material, Sec.~S4).  It might nevertheless be considered as an alternative mechanism for the weak SW lines in Py films covered by Ag antidot arrays previously reported in \cite{Sclenar}. It should be noted that this effect may not be so small in the case of much thicker magnetic films and for films covered by superconducting stripes, where induced currents are much higher. 

Thus, to explain the experimental results, we need much higher currents in the gold stripes to generate spatially inhomogeneous magnetic fields. Moreover, the proposed mechanism should explain the fact that these currents should be strong in the case of perpendicular ac magnetic field (configurations I and II) and be negligible for the in-plane configurations (III and IV). The appearance of such currents in thin conducting ferromagnetic films and their influence on the FMR have been studied recently (see \cite{Flovik1} and references therein) and were related to eddy currents flowing in the film plane. These currents circulate in closed loops along the sides of the film reaching the maximum values near the edges. For samples of our size ($3\times3$~mm) the eddy currents are in a predominantly inductive regime. Magnetic fields produced by these currents oppose the external field, substantially reducing its intensity especially in the center of the film, which strongly decreases the intensity of the uniform-mode line. The phase shift between the microwave field and field induced by eddy currents leads to an asymmetry of the line shape (Dyson lineshape \cite{Dyson,Flovik2}) due to Fano interference \cite{Fano}. 

The patterning of the film by arrays of gold stripes with much higher conductivity transforms the square film of permalloy into an artificial anisotropic metasurface, where eddy currents are channelled along gold stripes producing inhomogeneous magnetic fields in the vicinity of the stripes. As a result, a periodic modulation of the magnetic field on the permalloy surface appears, leading to coherent excitation of short SWs. It is worth noting that the amplitude of the local magnetic fields near the gold stripes can be much higher than external alternating field. A single stripe, coupled only to the film beneath it, carries about 0.11 of the current of an infinitely long isolated stripe driven by the same electromotive force (Appendix~\ref{app:rc}); the coupling of the stripes through the film increases the current by a further factor of about 1.6 (Supplemental Material, Sec.~S2). 

It should be pointed out that the current in the stripes can also be induced by the microwave electric field at the sample (see the Supplemental Material, Sec.~S1). Although for our measurements (in configurations I and II) carried out in the center of the cylindrical cavity this contribution seems to be small, it can be quite strong for some other experiments (for instance, VNA measurements). 

\section{\label{sec:level2} THEORY }

The theoretical description proceeds on three length scales. First,
the currents induced by the microwave field in the whole sample are
calculated, with the Py film and the stripe array treated as a
metamaterial consisting of two coupled conducting layers
(Sec.~\ref{sec:currents}). Next, we descend to the scale of the
microstructure: the current obtained for each part of the array is
assigned to the individual stripes, and the periodic magnetic field they
produce in the Py film is calculated (Sec.~\ref{sec:stripefield}).
Finally, this field, together with the cavity field, determines the
excitation of the spin-wave modes and the FMR spectrum
(Sec.~\ref{sec:susceptibility}). The harmonic time dependence
$\exp(i\omega t)$ is assumed for all microwave quantities.

\subsection{Currents in the Py--Au metamaterial}
\label{sec:currents}

The stripes (400~nm wide, 225~\textmu m long, period 5~\textmu m) cover
a sample of size $\mathcal W=3$~mm, placed in a cavity only about one order of
magnitude larger [Fig.~\ref{fig:geometry}(a)], so that the current in a
stripe is set by the whole sample.

On the millimetre scale, the Py film covered by about 6800 Au stripes,
arranged in $12\times12$ groups of 47 stripes with a pitch of 250~\textmu m, is treated as a
metamaterial, an anisotropic conducting layer consisting of two layers
[Fig.~\ref{fig:geometry}(b,c)]: the isotropic Py film and the layer of
stripes, which conducts only along the stripes, about six times better
than the film ($\sigma_{\rm Au}ab/L$ vs.\ $\sigma_{\rm Py}d$). The layers
are strongly coupled through the capacitance between a stripe and the
film beneath it, with or without an insulating spacer: over most of the
stripe length they act as two conductors connected in parallel, and the
current passes between them near the stripe ends, within about 35~\textmu m of them, much less than the stripe length (Appendix~\ref{app:rc}). This is consistent
with the similar spectra of samples S2 and S3. For the investigated samples the stripe current is limited mainly by the return path through the film, not by the resistance of the stripe (Appendix~\ref{app:rc}). 

At the cavity centre [Fig.~\ref{fig:geometry}(a)] the microwave
magnetic field is almost uniform over the sample and the electric field is
strongly reduced (Supplemental Material, Sec.~S1). When the film is normal to the
cavity axis (configurations I and II), the flux of the magnetic field
induces, by Faraday's law, currents circulating around the centre of
the sample [Fig.~\ref{fig:geometry}(b)]. The stripes tangential to the
circulation carry a large current, especially near the edges of the
sample.

Since the stripes are coupled to one another, through the film and
through the field of all induced currents, and the current in each
stripe varies along it, vanishing at its ends, the distribution of the
current has no analytic solution; we calculate it numerically with
a network model of the two layers. Both layers are divided into square
cells of side $\Delta=12.5$~\textmu m, i.e.\ 2.5 periods across the
stripes and 18 cells along a stripe; the accuracy and convergence of
this discretization are discussed in the Supplemental Material, Sec.~S2. A cell
$p=(p_x,p_y)$, centred at $(x_p,y_p)$, with $p_x$ counting the cells
across and $p_y$ along the stripes, contains a node of the film and,
within the groups, a node of the stripe layer, coupled to it through the
spacer capacitance (for the stripes deposited on the film with only a Ti adhesion layer, S3--S7, through a large conductance; Supplemental Material, Sec.~S2). The cells may contain several stripes but must
resolve the variation of the current along the stripes, which builds up from the stripe ends over $1/|\kappa|\approx35$~\textmu m (Appendix~\ref{app:rc}). Charge
conservation at node $p$ of either layer reads
\begin{equation}
\sum_q G_{pq}\bigl(V_p-V_q+U_{pq}\bigr)=-i\omega Q_p ,
\label{eq:network}
\end{equation}
where $q$ runs over the nearest neighbours of $p$ in the same layer,
$G_{pq}$ is the conductance of the link, $Q_p$ the charge on the spacer
capacitor, and
$U_{pq}=-i\omega\int_{\rm link}(\bm A_c+\bm A_{\rm ind})\cdot d\bm l$ the
electromotive force, with
$\bm A_c=\tfrac12B_c\,\hat{\bm z}'\times\bm r'$ the vector potential of
the uniform cavity field ($\bm r'$ measured from the cavity axis) and
$\bm A_{\rm ind}$ that of all induced currents; the equations are
therefore solved self-consistently (for details see the Supplemental
Material). The solution also gives the normal field at the film,
$\mathcal B_c$, i.e.\ the cavity field shielded by the induced currents.

The network describes the metamaterial on the scale of the cells. To
calculate the field that excites the spin waves, we pass from this
description to a local one, on the scale of the stripe period. This is
possible because the current changes appreciably only over several
cells along the stripes (tens of micrometres; Appendix~\ref{app:rc}) and over many cells across
the array. Within a cell the current is uniform: neighbouring stripes
carry the same current, and there are no inhomogeneities within a
stripe, since the stripes are thinner and narrower than the skin depth
of Au ($\approx0.8$~\textmu m). In cell $p$, the homogeneous stripe
layer, with the sheet current density $K_{{\rm Au},p}$ (the current per
unit width averaged over the period), is therefore replaced by the
$\Delta/L$ stripes it represents, each of which carries the current
\begin{equation}
I_p=K_{{\rm Au},p}\,L .
\label{eq:KAu}
\end{equation}
This current flows only within the cross-section of a stripe, so that
the current density in the array is
\begin{equation}
\bm j_s(\bm r)=
\begin{cases}
\hat{\bm y}\,I_p/(ab), & \bm r \text{ in a stripe of cell } p,\\
0, & \bm r \text{ between the stripes},
\end{cases}
\label{eq:js}
\end{equation}
where a stripe is assigned to the cell that contains its centre line.
The current density is thus confined to the stripes and constant within
a cell; it changes stepwise from cell to cell, along the stripes and
from one set of $\Delta/L$ stripes to the next. It is the source of the
field of the stripes.

\subsection{Periodic field of the stripe array}
\label{sec:stripefield}

The field of the stripes in the Py film follows from the Biot--Savart
law,
\begin{equation}
\bm h(\bm r)=\frac{1}{4\pi}\int_V
\frac{\bm j_s(\bm r')\times(\bm r-\bm r')}{|\bm r-\bm r'|^3}\,dV',
\label{eq:biot_savart}
\end{equation}
where the sources lie in the volume $V$ of the stripes, with the current
density of Eq.~(\ref{eq:js}), and the field point $\bm r$ lies in the
Py film. Only the stripe currents produce a periodic field; the current
in the Py film, practically uniform across the period, contributes only
to the shielding of the cavity field, i.e.\ to $\mathcal B_c$.

The periodic part of this field decays within $L/2\pi\approx0.8$~\textmu m
from the stripes, much less than the distances over which the current
changes (Sec.~\ref{sec:currents}). Locally, the array can therefore be
treated as an infinite periodic array of infinitely long stripes, all
carrying the same local current $I$, i.e.\ oscillating in phase with
the same amplitude; the steps of the current between neighbouring
cells, Eq.~(\ref{eq:js}), affect the field only within about
1~\textmu m of a cell boundary. The Biot--Savart integral then reduces
to one over the cross-section of a stripe, and the field of the array is
\begin{equation}
\bm h(x,z)=\sum_\nu\widetilde{\bm h}(x-\nu L,z),
\label{eq:h_array}
\end{equation}
where $\widetilde{\bm h}$ is the field of one stripe carrying the current
$I$, with $x$ and $z$ measured from its centre, and $\nu$ numbers the
stripes.

Averaged over the film thickness, which is the field acting on the
fundamental (thickness-uniform) spin-wave mode, the field of the array
is periodic in $x$ with the period $L$ and is expanded into the Fourier
series
\begin{equation}
\bm h(x)=\sum_n\bm h_n\,e^{ik_nx},\qquad
\bm h_n=\frac1L\int_{-\infty}^{\infty}\widetilde{\bm h}(x)\,e^{-ik_nx}\,dx ,
\label{eq:h_single}
\end{equation}
with $k_n=2\pi n/L$. The second expression follows from
Eq.~(\ref{eq:h_array}): the field of stripe $\nu$ enters with the phase
factor $e^{-ik_n\nu L}=1$, i.e.\ the fields of all stripes add
constructively for the wave vectors $k_n$, whereas for any other wave
vector they cancel. An array of stripes oscillating in phase therefore
excites only spin waves whose wavelengths, $L/n$, are integer fractions
of the period. The Fourier components are given in closed form in
Appendix~\ref{app:harmonics}; they are proportional to the local current $I$,
which in cell $p$ equals $I_p$. The field of the stripes has components
only along $\hat{\bm x}$ and $\hat{\bm z}$, and its zeroth Fourier component is a
uniform in-plane field across the stripes, of magnitude $|I|/(2L)$.

The cavity field at the film, $\bm h_c=\bm{\mathcal B}_c/\mu_0$, which
includes the shielding by the induced currents, is uniform on the scale
of the period and adds only to the zeroth Fourier component: the uniform mode is
driven by $\bm h_0+\bm h_c$, the modes $n\geq1$ by the Fourier components
$\bm h_n$ alone.

\subsection{Susceptibility and spin-wave modes}
\label{sec:susceptibility}

The resonance fields of the modes with the wave vectors $k_n=2\pi n/L$
selected by the array (Sec.~\ref{sec:stripefield}) follow from the
dispersion relation of a uniformly magnetized thin film. The static
field $\bm B_0=\mu_0\bm H_0$ and the equilibrium magnetization $\bm M_0$
lie in the film plane; the angle $\varphi$ is measured between them and
the stripe axis $y$ (Fig.~\ref{fig:geometry}), so that for
$\varphi=0$ the wave vectors $\bm k_n\parallel\hat{\bm x}$ are
perpendicular to $\bm M_0$. The dynamic magnetization and the microwave
field have two components perpendicular to $\bm M_0$: one in the film
plane ($\parallel$) and one along the film normal $z$ ($\perp$). Since
the field of the stripes has components only along $x$ and $z$, these
are $h_\parallel=h_x\cos\varphi$ and $h_\perp=h_z$. The mode frequencies
are
\begin{equation}
\omega=\sqrt{\Omega_{\parallel n}\Omega_{\perp n}},
\label{eq:omega}
\end{equation}
\begin{equation}
\begin{aligned}
\Omega_{\parallel n}&=\gamma\mu_0\Bigl(H_0+\frac{2A}{\mu_0M_s}k_n^2+M_sf(k_nd)\cos^2\varphi\Bigr),\\
\Omega_{\perp n}&=\gamma\mu_0\Bigl(H_0+\frac{2A}{\mu_0M_s}k_n^2+M_s[1-f(k_nd)]+H_a\Bigr),
\end{aligned}
\label{eq:omegas}
\end{equation}
where $\Omega_{\parallel n}$ and $\Omega_{\perp n}$ are the stiffnesses of
the in-plane and out-of-plane components of the magnetization, $M_s$ is
the saturation magnetization, $A$ the exchange stiffness, $\gamma$ the
gyromagnetic ratio, $H_a$ the perpendicular anisotropy field ($H_a<0$
for an anisotropy favouring perpendicular magnetization, so that
$M_s+H_a=M_{\rm eff}$), and $f(x)=1-(1-e^{-|x|})/|x|$ the thin-film function, here with $x=k_nd$ ($d$ is the Py thickness)~\cite{KalinikosSlavin1986}.
In configurations I and III ($\varphi=0^\circ$), $\bm k_n\perp\bm M_0$
(Damon--Eshbach, DE, geometry): the frequency increases with $k$, so that
at fixed frequency the resonance fields of the modes $n\geq1$ lie below
that of the uniform mode. In configurations II and IV
($\varphi=90^\circ$), $\bm k_n\parallel\bm M_0$ (backward-volume, BV,
geometry): the group velocity changes sign and is about ten times
smaller, so that the resonance fields of the modes $n\geq1$ lie above
that of the uniform mode, spaced by less than the linewidth, and these
modes merge with the $n=0$ line.

Linearizing the Landau--Lifshitz--Gilbert equation gives the Polder
susceptibility, for the components $(\parallel,\perp)$,
\begin{equation}
\begin{aligned}
\bm\chi_n&=\frac{\omega_M}{D_n}
\begin{pmatrix}\Omega_{\perp n}+i\alpha\omega & i\omega\\ -i\omega & \Omega_{\parallel n}+i\alpha\omega\end{pmatrix},\\
D_n&=(\Omega_{\parallel n}+i\alpha\omega)(\Omega_{\perp n}+i\alpha\omega)-\omega^2,
\end{aligned}
\label{eq:chi}
\end{equation}
with $\omega_M=\gamma\mu_0M_s$ and $\alpha$ the Gilbert damping.

In a thin film the precession is strongly elliptical: the in-plane
field $h_\parallel$ couples to it through $\Omega_{\perp n}$, the normal
field $h_\perp$ through $\Omega_{\parallel n}$. Since
$\Omega_{\parallel 0}/\Omega_{\perp 0}\approx0.1$, an in-plane field
perpendicular to $\bm M_0$ excites the modes about ten times more
efficiently than a normal field, whereas an in-plane field parallel to
$\bm M_0$ does not excite them. The amplitudes of the spectral lines are
calculated for each cell and averaged over the sample; since they are
quadratic in the field, they contain the mean square of the stripe
current, which does not vanish although the circulating current changes
sign between the two halves of the array. The amplitudes of the spectral lines and the detected signal are given in
Appendix~\ref{app:signal}.

The developed model leads to the following statements:
\begin{itemize}
\item \emph{Configuration I.} The circulating currents flow along the
stripes. The in-plane component of the field of the stripe currents is
perpendicular to
$\bm M_0$: its uniform part excites the $n=0$ mode, and its Fourier components
excite the DE modes $n\geq1$ efficiently. The normal cavity field,
shielded by the induced currents, excites the uniform mode only weakly.
\item \emph{Configuration II.} The stripes carry the same circulating
currents, but they are perpendicular to $\bm M_0$, so that the in-plane
component of their field is parallel to $\bm M_0$. The BV modes are
excited only by the weakly coupled normal component and merge with the
$n=0$ line, which is excited by the shielded normal cavity field.
\item \emph{Configuration III.} The cavity field lies in the film plane,
perpendicular to $\bm M_0$, and excites the uniform mode efficiently.
There is no flux through the film and no circulating current; the modes
$n\geq1$ are absent in the model (weak lines driven by the electric field of the cavity are discussed in Sec.~\ref{sec:mechanisms}).
\item \emph{Configuration IV.} As in III, the in-plane cavity field
excites the uniform mode efficiently, and the spectrum consists of the
$n=0$ line alone.
\end{itemize}
The measured and calculated spectra of the four configurations are
compared in Fig.~\ref{fig:configurations}, and the gradual transition from
configuration~I to II, obtained by rotating the sample about $z'$, in Fig.~\ref{fig:transition}.

\section{Results and Discussion} With the amplitude, the field offset and a linear background as the only
adjusted quantities (Fig.~\ref{fig:configurations}), the model reproduces the
positions, spacing, widths and relative intensities of the
stripe-induced lines in configuration~I, as well as their nearly
dispersive shape, which follows from the instrumental phase determined
independently in configurations III and IV. In configuration~II it
reproduces the broadened, nearly dispersive single line formed by the
$n=0$ line and the merged BV modes; this shape depends on the phase of
the shielded normal field and is reproduced only when the field of the
induced currents is included self-consistently. In configurations III
and IV the model gives the $n=0$ line alone. Since configurations I and
II were measured in one series, their intensities can also be compared:
the measured intensity of configuration~II relative to configuration~I
is about 1.5 times larger than the calculated one. In configuration~I
the $n=0$ line is somewhat weaker in the experiment than in the model.

Figure~\ref{fig:transition} shows the spectra measured while the sample was
rotated about $z'$, in steps of $10^\circ$, from
configuration~I ($\varphi\approx5^\circ$) to configuration~II ($\varphi\approx85^\circ$),
together with the model. The rotation does not change the currents in the
frame of the sample, since the cavity field near the axis is uniform and
the field it induces is rotationally symmetric. It changes only the
angle $\varphi$ between $\bm M_0$ and the stripes, i.e.\ the angle $90^\circ-\varphi$ between $\bm k_n$ and $\bm M_0$, and the
orientation of the stripe field with respect to $\bm M_0$. Three effects
follow:

\emph{Spacing and position of the lines $n\geq1$.} The dipolar term
$M_sf(k_nd)\cos^2\varphi$ in $\Omega_{\parallel n}$, which makes the group velocity
of the DE modes positive, decreases with $\varphi$. The wave vectors are
fixed by the period, so that successive modes, whose wave vectors
differ by $2\pi/L$, differ less and less in frequency, and at fixed
frequency their resonance fields approach the $n=0$ line. For small $k_nd$
the frequency of a mode equals that of the uniform mode when
$\cos^2\varphi\simeq H_0/(H_0+M_{\rm eff})\approx0.1$, i.e.\ at
$\varphi\approx70^\circ$; at larger angles the group velocity is negative
(BV), and the lines $n\geq1$ appear above the $n=0$ line, closely spaced
and merged with it.

\emph{Intensity of the lines $n\geq1$.} The in-plane component of
the stripe field, directed across the stripes, has the component
$\cos\varphi$ perpendicular to $\bm M_0$; since it couples through
$\Omega_{\perp n}$, its contribution decreases as $\cos^2\varphi$. At large
angles only the normal component remains, which couples about ten times
more weakly, so that the stripe-induced lines fade.

\emph{The $n=0$ line.} Its position does not change: the FMR
frequency of the film does not depend on the in-plane orientation of the
static field. Its excitation does: the uniform in-plane stripe field,
efficient and with the phase of the stripe currents, decreases as
$\cos\varphi$, whereas the excitation by the normal cavity field, weak and
with the phase of the shielded field, does not depend on $\varphi$. The
mixing angle of the line therefore changes, and in configuration II the
nearly dispersive $n=0$ line combines with the BV modes of opposite sign
into the asymmetric line of Fig.~\ref{fig:configurations}(a), configuration II.

The model reproduces this evolution. For each angle the amplitude and
the field offset of the theory are adjusted.  With the offset of the goniometer taken into account, the fitted
field offsets stay within $-0.3$ and $+0.8$~mT, i.e.\ within a quarter of the linewidth (Supplemental Material, Sec.~S5).

 The presented theoretical model is in good agreement with the experimental data and allows us to explain almost all peculiarities observed. Some deviations of the absolute values of the intensities are due to the variation of resonance conditions during the measurements and sample preparation. Nevertheless, it should be pointed out that there is one problem that requires further investigation. This is the relative intensity of the FMR peak to the intensities of the SWs for different thicknesses of gold stripes. For the investigated samples, the main contributions to FMR and SWs mode intensities are the magnetic fields produced by stripes. Our calculations have shown that, for the samples with strong stripe currents (S2, S3 and S7), neither the size of the films nor their shape can strongly change this relation. These factors can affect the absolute values of the modes intensity and asymmetry of the lines but not the relation. The same applies to the conductivity of Py and Au (Nb), which can differ from the bulk values, and to the measurement conditions (like Q-factor variation). The relation should be almost the same for the reasonable parameters. When the theory is scaled to the lines $n\geq1$, the measured $n=0$ line agrees with it for S2, S3 and S7 (ratio 0.72, 0.74 and 0.95), but exceeds it by a factor of 2.0 for S4 and 2.5 for S5, which have thinner stripes, and by a factor of 6.3 for S1 with the Nb stripes (Supplemental Material, Sec.~S8). The discrepancy thus grows as the stripe current decreases (root-mean-square current 7.2, 6.4, 6.7, 4.5 and 2.6~\textmu A for S2, S7, S4, S5 and S1), which suggests an additional excitation of the uniform mode, independent of the stripes, that is not included in the model, e.g.\ an in-plane component of the microwave magnetic field at the sample. In the model, the uniform line is driven by the in-plane field of the stripe currents and by the shielded normal cavity field, whose contributions differ in phase by $104$--$155^\circ$ and partly cancel; when the stripe current is weak, as in S1, the two are comparable and the calculated $n=0$ line is close to a minimum, very sensitive to the shielding and to the position of the sample (Supplemental Material, Sec.~S8). The microwave electric field does not account for it: the stripe currents it drives at the cavity centre, or for a sample displaced by 1.7~mm, change the calculated $n=0$ line by less than 10\,\%.  

\subsection{Effects not included in the model}
\label{sec:mechanisms}

\emph{Faraday loops within a stripe.} The electromotive
field that drives current loops within the width of a stripe is smaller
than that driving the circulating currents along the stripes by about the
ratio of the stripe width to the sample size, i.e.\ by a factor of about
$4\times10^{-4}$. These loops have no uniform component, and for the
modes $n=1$--10 the Fourier components of their field are
$2\times10^{-4}$--$5\times10^{-3}$ of those of the circulating currents;
they are negligible (Supplemental Material, Sec.~S4).

\emph{Electric field of the cavity.} Besides the solenoidal
field, which is equivalent to the flux through the sample, the cavity
electric field has a small uniform component $E_u$, caused by the
coupling aperture and comparable to the root-mean-square solenoidal
field over the array (about 0.6 of it; Supplemental Material, Secs.~S1 and S4).
It is not related to the flux and is not included in the model. Being
curl-free on the scale of the sample, it is largely screened by charges
at the edges of the Py film (to about 18\,\%). In configuration~I the
resulting current, estimated with the response of a single stripe
(Appendix~\ref{app:rc}), changes the intensities of the stripe-induced
lines by about 1\,\%. In configuration~III, where no flux passes through
the film, the electric field is the only drive of the stripes. The weak
stripe-induced lines seen there, of about 2\,\% of the $n=0$ line
[Fig.~\ref{fig:configurations}(b)], are about 16 times stronger than
estimated from $E_u$ alone. They are reproduced, as in
Fig.~\ref{fig:configurations}(b), if the film plane is displaced from
the cavity axis by $x_0\approx1.7$~mm, so that the solenoidal electric
field has the component $\omega B_cx_0/2$ along the stripes
(Supplemental Material, Sec.~S3). In configuration~IV this component is
perpendicular to the stripes, and no stripe-induced lines appear.

\emph{Back-action and other effects.} The back-action of the
magnetization dynamics on the currents is neglected: the in-plane
component of the precessing magnetization produces a flux through the
loop formed by a stripe and the film beneath it, but the field of the
resulting current is only about $4\times10^{-3}$ of the driving field at
resonance. The inductance of the loop formed by a stripe and the film beneath it is also negligible (Appendix~\ref{app:rc}). 

For the sake of simplicity, we do not include the effects related to the variation of the currents between the nearest stripes, nor to the phase difference in their induced magnetic fields. This can result in small line broadening and shift of the resonance lines position.

\section{\label{sec:level1} Summary}

We have experimentally demonstrated that a spatially uniform microwave magnetic field can excite in-plane quantized standing spin-wave modes in a ferromagnetic film covered by a periodic array of metallic stripes. The effect depends crucially on the orientation of the static and alternating magnetic fields. When the alternating field is perpendicular to the film plane and the static field is applied along the stripes, up to 10–13 modes are resolved, and the intensities of the lowest-order modes can substantially exceed that of the uniform mode, which cannot be explained by the previously considered mechanisms of spin-wave excitation. We have shown that the effect originates from the eddy currents induced by the microwave flux through the Py film. The  conducting gold stripes transform the film into an anisotropic metasurface: connected to the film in parallel, either directly or capacitively through a thin spacer, they take over a large part of the eddy currents, which therefore flow mainly along the stripes. Carrying in-phase longitudinal currents, the stripe array thus acts as a secondary antenna whose periodic magnetic field excites spin waves with wave vectors set by the stripe period.
This explanation is also consistent with the spectra observed in the other field configurations. An in-plane alternating field produces no flux through the film and hence no currents, so that only the uniform mode is practically observed. For the out-of-plane alternating field, when the static field is rotated in-plane, the modes change from the Damon–Eshbach to the backward-volume geometry, the spin-wave lines weaken and merge with the uniform mode.

The developed theoretical network model shows good agreement with the experimental data, reproducing not only the resonance positions but also the linewidths, relative intensities of the spin-wave modes, and their evolution with the orientation of the static magnetic field.  

Since the spin-wave spectrum is controlled simply by the stripe period, such hybrid metal–ferromagnet metasurfaces offer a straightforward way to access high-frequency spin-wave modes in low magnetic fields, which is promising for magnonic and microwave applications.

\begin{acknowledgments}
J.K. and J.W.K. acknowledge financial support from the National Science Centre, Poland, through Grant No.~UMO-2021/43/I/ST3/00550, and P.G. through Grant No.~UMO-2024/53/B/ST3/02188.
V.G. is grateful for support from NRFU Grant No.~2025.07/0132 and STCU Grant 9918.
J.H. and M.U. acknowledge support from the Grant Agency of the Czech Republic, Project No.~23-04120L (FLUMAG).
J.Kl., O.W., and M.U. acknowledge support from Project No.~CZ.02.01.01/00/22\_008/0004594 (TERAFIT). J.Kl. acknowledges the Brno Ph.D. Talent scholarship.
The sample fabrication and the BLS and XRR measurements were carried out at CzechNanoLab Research Infrastructure supported by MEYS CR (LM2023051).
\end{acknowledgments}

\section*{Conflict of Interest}
The authors declare no conflict of interest.

\section*{Author Contributions}
V.G. conceived the study and supervised the experimental part of the
work. V.G. and J.K. performed the cavity FMR measurements. E.P., J.H.,
and M.U. designed and fabricated the samples (Py deposition,
electron-beam lithography, and deposition of the Au and Nb stripes);
J.Kl. measured the thickness of the Py film by X-ray reflectivity, and
O.W. measured its exchange stiffness by Brillouin light scattering.
M.U. coordinated the fabrication of the samples and their
characterization (geometry and material parameters). J.K., P.G., and
J.W.K. developed the theoretical model of the film--stripe
metamaterial. P.G. calculated the microwave fields of the cavity by the
finite-element method, V.B. checked the dispersion relation for S2 by micromagnetic simulations (MuMax3), and J.K. and J.W.K. calculated the currents in
the metamaterial with the network model and the resulting spin-wave
spectra. V.G., J.K., and J.W.K. analyzed the experimental data and
compared them with the model. J.W.K. supervised the theoretical part of
the work. V.G. and J.W.K. coordinated the project. J.K. prepared the
first draft of the manuscript. All authors discussed the results and
contributed to the revision of the manuscript.

\section*{Data Availability}
The FMR spectra measured in this study (in-plane and out-of-plane angular series of samples S1--S7, with the acquisition parameters and a description of the data format) are openly available in Zenodo at https://zenodo.org/records/25523727.

\appendix
{

\section{Fourier components of the stripe field}
\label{app:harmonics}

For stripes of width $a$ and thickness $b$, separated from the film by
a distance $s$ (spacer and adhesion layers) and carrying the current $I$, the Fourier components of Eq.~(\ref{eq:h_single}), averaged over the film thickness
$d$ ($z$ along the normal, from the film towards the stripes), are
\begin{equation}
\begin{gathered}
h_{x,n}=-\frac{I}{2L}F_n,\qquad h_{z,n}=i\,{\rm sgn}(n)\frac{I}{2L}F_n,\\
F_n=\frac{\sin(k_na/2)}{k_na/2}\,e^{-|k_n|s}\,\bigl[1-f(k_nb)\bigr]\bigl[1-f(k_nd)\bigr].
\end{gathered}
\label{eq:app_hn}
\end{equation}
Here $f$ is the thin-film function of Eq.~(\ref{eq:omegas}); the last two factors average $e^{-|k_n|z}$ over the stripe and film thicknesses.
For $n=0$, $F_0=1$ and $h_{z,0}=0$. The decrease of $F_n$ with $n$ is set
mainly by the width and thickness of the stripes: for S2 and S3
($a=400$~nm, $b=90$~nm, $s=11$ and 3~nm) $F_{10}=0.11$ and 0.12, for S7 ($a=200$~nm, $s=5$~nm) $F_{10}=0.39$
(Fig.~\ref{fig:thickness}).

\section{Line amplitudes and detected signal}
\label{app:signal}

Near the resonance field $H_n$ of mode $n$,
$D_n\simeq\gamma\mu_0(\Omega_{\parallel n}+\Omega_{\perp n})[(H_0-H_n)+i\Gamma_H]$,
with $\Gamma_H=\alpha\omega/(\gamma\mu_0)$. By reciprocity, the change of
the complex eigenfrequency of the cavity is
$\delta\tilde\omega\propto-\sum_nC_n/[(H_0-H_n)+i\Gamma_H]$, with
\begin{equation}
\begin{gathered}
C_n=\frac{\omega_M\bigl\langle\bm h_{-n}^{T}\bm M_n\bm h_n
+\bm h_n^{T}\bm M_n\bm h_{-n}\bigr\rangle}{\gamma\mu_0(\Omega_{\parallel n}+\Omega_{\perp n})},\\
\bm M_n=\begin{pmatrix}\Omega_{\perp n}&i\omega\\ -i\omega&\Omega_{\parallel n}\end{pmatrix},
\end{gathered}
\label{eq:app_Cn}
\end{equation}
where $\bm h_n=(h_{\parallel,n},h_{\perp,n})$ (Sec.~\ref{sec:susceptibility}),
$\langle\cdots\rangle$ is the average over the cells of the network, and
for $n=0$ only $\bm h_0^T\bm M_0\bm h_0$ appears, with $\bm h_0+\bm h_c$
in place of $\bm h_0$. In configurations I and II the uniform stripe
field is in plane and the cavity field normal, so that their cross term
vanishes. The bridge detects, with the instrumental phase
$\phi_{\rm instr}$,
\begin{equation}
S(H_0)=-\operatorname{Im}\Bigl[e^{-i\phi_{\rm instr}}\sum_n\frac{C_n}{(H_0-H_n)+i\Gamma_H}\Bigr],
\label{eq:app_signal}
\end{equation}
and the measured quantity is $dS/dB_0$, with $B_0=\mu_0H_0$. Each line is a mixture of the
absorptive and dispersive Lorentzians with the mixing angle
$\phi_{\rm instr}-\arg C_n$. The instrumental phase is
determined in configurations III and IV: there the flux through the film
vanishes, the $n=0$ line is excited only by the uniform cavity field and
$C_0$ is real and positive, so the asymmetry of this line gives directly
$\phi_{\rm instr}=14.7^\circ$. This value is used for all samples and configurations (see Supplemental Material, Sec.~S5, for its possible variation between the samples).

\section{Current of a single stripe}
\label{app:rc}

A stripe ($-l/2\le y\le l/2$) with the resistance $R'=1/(\sigma_{\rm Au}ab)$
and the capacitance to the film $C'=\epsilon_0\epsilon_ra/g$ per unit
length, and the film strip beneath it, one period wide
[$R'_{\rm Py}=1/(\sigma_{\rm Py}dL)$], form a line driven by the
electromotive force $\mathcal E_s$ per unit length
($\mathcal E_s=-i\omega\mathcal B_cx/2$ for the circulating currents).
With $I=0$ at the stripe ends,
\begin{equation}
\begin{gathered}
I(y)=\frac{\mathcal E_s}{R'+R'_{\rm Py}}\left[1-\frac{\cos\kappa y}{\cos(\kappa l/2)}\right],\\
\kappa^2=-i\omega(R'+R'_{\rm Py})C'.
\end{gathered}
\label{eq:app_Iy}
\end{equation}
For S2, $R'=6.8\times10^5~\Omega$/m, $R'_{\rm Py}=4.2\times10^6~\Omega$/m,
$C'=2.8$~nF/m and $1/|\kappa|\approx35$~\textmu m $\ll l$: the current
passes between the stripe and the film near the ends, and a thin spacer
couples them almost as well as a galvanic contact (S2 vs.\ S3). The
current is limited mainly by $R'_{\rm Py}$; averaged over the stripe, it
is $\eta\approx0.11\,e^{i16^\circ}$ of that of an infinitely long
isolated stripe, $\mathcal E_s/R'$. For Nb stripes (S1), with $\sigma_{\rm Nb}=3.7\times10^6$~S/m, $R'$ exceeds $R'_{\rm Py}$ and the current is about half of that for Au; in the network model, which includes the coupling of the stripes through the film, the root-mean-square stripe current in S1 is 0.36 of that in S2.
The inductance of the stripe--film loop,
$\omega L'\approx\omega\mu_0[s+(b+d)/2]/a\approx10^4~\Omega$/m, is
negligible.

}

\bibliography{journals_iso,biblio}%

\clearpage
\clearpage\mbox{}\AddToShipoutPictureFG*{\AtPageLowerLeft{\includegraphics[page=1,width=\paperwidth,height=\paperheight]{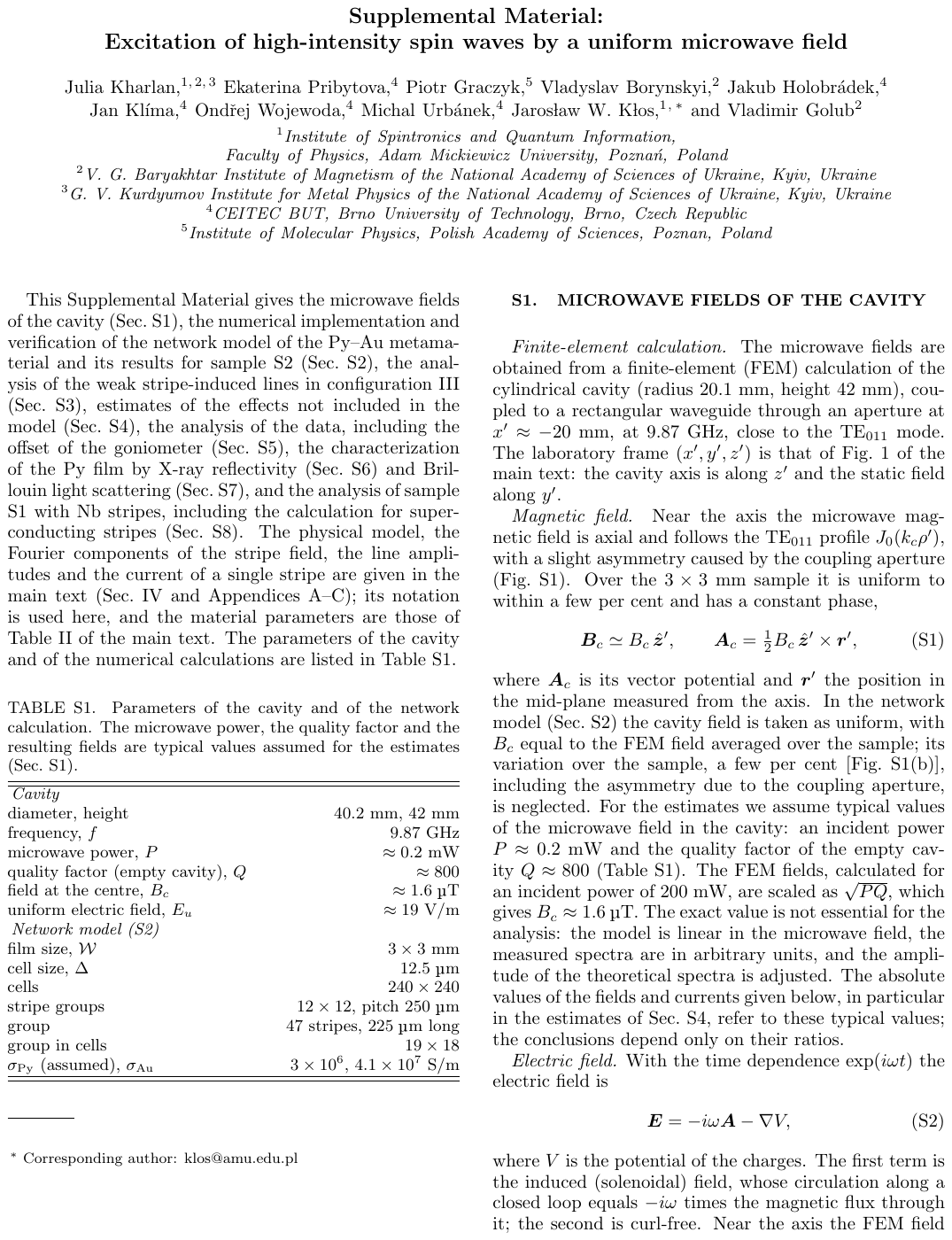}}}\thispagestyle{empty}
\clearpage\mbox{}\AddToShipoutPictureFG*{\AtPageLowerLeft{\includegraphics[page=2,width=\paperwidth,height=\paperheight]{SM_compiled.pdf}}}\thispagestyle{empty}
\clearpage\mbox{}\AddToShipoutPictureFG*{\AtPageLowerLeft{\includegraphics[page=3,width=\paperwidth,height=\paperheight]{SM_compiled.pdf}}}\thispagestyle{empty}
\clearpage\mbox{}\AddToShipoutPictureFG*{\AtPageLowerLeft{\includegraphics[page=4,width=\paperwidth,height=\paperheight]{SM_compiled.pdf}}}\thispagestyle{empty}
\clearpage\mbox{}\AddToShipoutPictureFG*{\AtPageLowerLeft{\includegraphics[page=5,width=\paperwidth,height=\paperheight]{SM_compiled.pdf}}}\thispagestyle{empty}
\clearpage\mbox{}\AddToShipoutPictureFG*{\AtPageLowerLeft{\includegraphics[page=6,width=\paperwidth,height=\paperheight]{SM_compiled.pdf}}}\thispagestyle{empty}
\clearpage\mbox{}\AddToShipoutPictureFG*{\AtPageLowerLeft{\includegraphics[page=7,width=\paperwidth,height=\paperheight]{SM_compiled.pdf}}}\thispagestyle{empty}
\clearpage\mbox{}\AddToShipoutPictureFG*{\AtPageLowerLeft{\includegraphics[page=8,width=\paperwidth,height=\paperheight]{SM_compiled.pdf}}}\thispagestyle{empty}
\clearpage\mbox{}\AddToShipoutPictureFG*{\AtPageLowerLeft{\includegraphics[page=9,width=\paperwidth,height=\paperheight]{SM_compiled.pdf}}}\thispagestyle{empty}
\clearpage
\end{document}